%% file: zz_mainPRD.tex
\documentclass[%
 reprint,
 amsmath,amssymb,
 aps,
 prd,
]{revtex4-2}
\usepackage{import}
\import{./}{zz_preamble.tex}
\usepackage{xcolor}

\begin{document}

\title{Stability of shells around $(2+1)$-dimensional black holes and point particles}

\author{Cameron R D Bunney}
\email{cameron.bunney@kcl.ac.uk}
\affiliation{School of Physics and Astronomy, University of Nottingham, University Park, Nottingham, NG7 2RD, UK}
\affiliation{Nottingham Centre of Gravity, University of Nottingham, University Park, Nottingham, NG7 2RD, UK}
\affiliation{Department of Physics, King’s College London, University of London, Strand, London, WC2R 2LS, UK}

\author{Robert B Mann}
\email{rbmann@uwaterloo.ca}
\affiliation{Department of Physics and Astronomy, University of Waterloo, Waterloo, Ontario, N$2$L $3$G$1$, Canada}
\affiliation{Perimeter Institute for Theoretical Physics, $31$ Caroline St., Waterloo, Ontario, N$2$L $2$Y$5$, Canada}

\date{December $2026$}

\begin{abstract}
The linear mechanical stability of thin shells of stress energy surrounding ($2+1$)-dimensional black holes and point particles is investigated. We show that when the interior and exterior metrics are black-hole solutions, there exist no stable thin-shell configurations with positive stress energy and a causal speed of sound. By contrast, we show that when the interior and exterior metrics are point-particle solutions, all thin-shell configurations with positive stress energy and causal propagation speed are stable against radial perturbations. Configurations comprising an interior point-particle metric and exterior black-hole metric may be stable or unstable depending on the parameter regime. In all cases, we find that the dominant energy condition is a necessary condition for the stability of a given configuration.
\end{abstract}

\maketitle

\section{Introduction}\label{sec:intro}
Einstein gravity with a negative cosmological constant in three dimensions provides a theoretical laboratory for understanding complex and fundamental aspects of classical and quantum gravity. The absence of local gravitational degrees of freedom renders in many cases mathematically tractable models for the study of gravitational phenomena. Despite this lack of local gravitational degrees of freedom, physically relevant global structures can be constructed by performing non-trivial identifications in the geometry. The most famous of such constructions is the black-hole solution of Bañados, Teitelboim, and Zanelli (BTZ)~\cite{BTZoriginal,BTZgeometry}, which exhibits many features of the higher-dimensional Schwarzschild black hole. More recently~\cite{CMetricOriginalAstorino,Accin3D,RuthAccBH,BunneyAccRot}, global identifications on anti-de Sitter (AdS) spacetime have been used to construct three-dimensional analogues of accelerating black holes~\cite{LeviCivita:1917,Weyl:1919,KinnersleyWalker:1970,PlebanskiDemianski:1976,Podolsky:2002}.

Beyond global identifications, a second method of constructing new spacetimes is by Israel's thin-shell formalism~\cite{Israel_thin_shell}. By prescribing a hypersurface, one may glue together two spacetimes along that hypersurface. Then, continuity of the induced geometry, together with Einstein's field equations in the distributional sense, allows the prescribed hypersurface to be interpreted as an infinitely thin shell of stress energy. Thin shells have been used to model the collapse of dust to form black holes~\cite{Oppenheimer_Snyder,Ross:1992ba,Mann:2006yu}, as well as model more exotic objects such as wormholes~\cite{VisserThinShellWormholes} and gravastars~\cite{Gravastar}.

Whether a thin-shell construction may exist in nature depends on its stability against perturbations. The stability of thin shells around $3+1$ Schwarzschild black holes were investigated in~\cite{LoukoStability}, whilst studies of the stability of thin shells in $2+1$ dimensions have been principally concerned with wormhole constructions~\cite{WormholeStability1,WormholeStability2}. However, additional properties such as the thermodynamics of thin shells in $2+1$ dimensions have been investigated in detail~\cite{LemosFlatShell,LemosThinShellEntropy,LemosThinShellRotating} and even non-circularly symmetric ($2+1$)-dimensional thin shells have been considered~\cite{BunneyShell}.

Aided by the mathematical tractability afforded by the BTZ metric, we investigate the stability of thin shells against radial perturbations.
In section~\ref{sec:formalism}, we introduce the thin-shell formalism due to Israel and consider two BTZ spacetimes with different mass parameters glued across a constant-radius hypersurface. We interpret the stress energy of the thin shell in terms of a perfect fluid and determine the energy density and pressure of equilibrium shells. We introduce an equation of state linearised about an equilibrium configuration and derive an equation of motion for the shell.

In section~\ref{sec: stab analysis}, we consider the stability of the thin shells against radial perturbations. We assume the shell energy density to be positive and the speed of sound on the shell to be at most the speed of light (causal). We identify a polynomial in two variables, whose overall sign determines whether the shell configuration is stable and causal. As the BTZ metric can describe both black holes and point particles, we consider the three cases separately: black hole-black hole thin shells, black hole-point particle thin shells, and point particle-point particle thin shells. We note that thin shells constructed with a black-hole interior and point-particle exterior must have a negative energy density. For black hole-black hole thin shells, we prove that there are no stable and causal configurations, whilst for point particle-point particle thin shells, we prove that all configurations are mechanically stable. Black hole-point particle thin shells fall into two categories depending on the relative magnitude of the black hole and point particle masses. Across all parameter regimes, we identify that the dominant energy condition is a necessary but not sufficient condition for causality and mechanical stability. Finally, we conclude with a discussion of the results in section~\ref{sec:conc}.

\section{Thin-shell formalism}\label{sec:formalism}
We consider a spacetime separated into two regions $\ms{V}^+$ and $\ms{V}^-$ by a hypersurface $\Sigma$. We will denote spacetime indices using Greek indices and hypersurface indices with Latin indices. We assume each region to be described by the BTZ metric,
\begin{subequations}\label{eq:ext metric}
    \begin{align}
    \dd s_\pm^2&~=~-f_\pm(r)\dd t_\pm^2+\frac{\dd r^2}{f_\pm(r)}+r^2\dd\theta^2\,,\\
    f_\pm(r)&~=~\frac{r^2}{\ell^2}-M_\pm\,.
    \end{align}
\end{subequations}The BTZ metric~\cite{BTZoriginal,BTZgeometry,CarlipBTZ} is a solution to Einstein gravity in $2+1$ dimensions with a negative cosmological constant $\Lambda=-1/\ell^2$, where $\ell$ is the anti-de Sitter length scale. The solution is locally and asymptotically AdS.

The BTZ metric~\eqref{eq:ext metric} describes several physically distinct geometries depending on the value of $M_\pm$. For $M_\pm\geq0$, the metric describes a spinless black hole of mass $M_\pm$ with a horizon at $r_h=\ell\sqrt{M_\pm}$. For $-1<M_\pm<0$, the spacetime exhibits an angular deficit, interpreted as a particle of positive mass at the centre of the spacetime~\cite{Deser_massdefect,Ashtekar_massdefect,HiscockDefectMass}. For $M_\pm=-1$, the geometry is that of global AdS$_3$. For $M_\pm<-1$, there is an angular excess, interpreted as a particle of negative mass at the centre of the spacetime.

\subsection{Shell construction}\label{subsec: shell construct}
We construct a shell at $\xx^{\pm\mu}(\tau)=(T_\pm(\tau),R(\tau),\theta)$, where $\tau$ is the proper time of an observer on the hypersurface $\Sigma$. We choose $(\tau,\theta)$ as the shell's intrinsic coordinates. The three-velocity of an observer on the shell is
\begin{equation}\label{eq:shell four velocity}
    u^{\pm\mu}~=~(\dot{T}_\pm,\dot{R},0)\,,
\end{equation}and the normalisation of the three-velocity determines the function $T_\pm$,
\begin{equation}
    \dot{T}_\pm(\tau)~=~\frac{1}{f_\pm(R(\tau))}\sqrt{\dot{R}^2(\tau)+f_\pm(R(\tau))}\,.
\end{equation}We note that $\dot{T}_\pm>0$ for a future-directed three-velocity.

The first junction condition requires continuity of the induced metrics, $\dd s_+|_\Sigma=\dd s_-|_\Sigma$~\cite{Israel_thin_shell}. By choosing the shell's proper time $\tau$ as the timelike coordinate, the first junction condition is automatically satisfied,
\begin{equation}
    \dd s_\pm^2|_\Sigma~=~-\dd\tau^2+R^2(\tau)\dd\theta^2\,.
\end{equation}We denote the induced metric on the shell by $h_{ab}=\text{diag}(-1,R^2(\tau))$.

The hypersurface $\Sigma$ may be interpreted as a thin shell of stress energy, that is governed by the Lanczos equation (second junction condition)~\cite{Israel_thin_shell},
\begin{equation}\label{eqn:: Lanczos equation}
    S_{ab}~=~-\frac{1}{8\pi}\lr{\lrb{K_{ab}}-\lrb{K}h_{ab}}\,,
\end{equation}where $K_{ab}$ is the extrinsic curvature, $K=h^{ab}K_{ab}$ is the trace of the extrinsic curvature, and the square bracket notation means $\lrb{A}=A(\ms{V}^+)|_\Sigma-A(\ms{V}^-)|_\Sigma=\lrl{A^+}{\Sigma}-\lrl{A^-}{\Sigma}$ for any tensorial quantity $A$. For diagonal metrics in $2+1$ dimensions, such as~\eqref{eq:ext metric}, the stress energy~\eqref{eqn:: Lanczos equation} takes the simple form
\begin{equation}\label{eq:simplify S}
\begin{aligned}
   S_{\tau\tau}&~=~\frac{h_{\tau\tau}h^{\theta\theta}}{8\pi}[K_{\theta\theta}]\,,\\
   S_{\theta\theta}&~=~\frac{h_{\theta\theta}h^{\tau\tau}}{8\pi}[K_{\tau\tau}]\,,\\
   S_{\theta\tau}&~=~0\,.
\end{aligned}
\end{equation}

The extrinsic curvature is given by
\begin{equation}
    K^\pm_{ab}~=~\left.\lr{\nabla_\mu n^\pm_\nu}\right|_\Sigma{\ee^\pm}^\mu_a{\ee^\pm}^\nu_b\,,
\end{equation}
where $n^\pm_\mu$ is the outward-facing unit normal to $\Sigma$ in $\ms{V}^\pm$,
\begin{equation}
    n^\pm_\mu~=~(-\dot{R},\dot{T}_\pm,0)\,,
\end{equation}that satisfies $n^{\pm\mu} n^\pm_\mu=1$ and $n^\pm_\mu u^{\pm\mu}=0$.

The vectors ${\ee^\pm_a}^\mu$ allow us to project from $\ms{V}^\pm$ to the hypersurface $\Sigma$ and relate the metrics $g^{\pm}_{\mu\nu}$ to the induced metric $h_{ab}$,
\begin{equation}h_{ab}~=~\left.g^\pm_{\mu\nu}\right|_\Sigma{\ee^\pm}^\mu_a{\ee^\pm}^\nu_b\,.
\end{equation}We have
\begin{subequations}\label{eqn:: projectors}
    \begin{align}
        {\ee^\pm_\tau}^\mu&~=~(\dot{T}_{\pm},\dot{R},0)~=~u^{\pm\mu}\,,\\
        {\ee^\pm_\theta}^\mu&~=~(0,0,1)\,,\\
    \end{align}
\end{subequations}where $u^{\pm\mu}$ is the three-velocity of the shell~\eqref{eq:shell four velocity}.

The nonzero components of the extrinsic curvature are
\begin{subequations}\label{eq:K components}
    \begin{align}
        K^\pm_{\tau\tau}&~=~-n^\pm_\mu a^{\pm\mu}\,,\\
        K^\pm_{\theta\theta}&~=~-\left.\Gamma_{\theta\theta}^\alpha\right|_\Sigma n^\pm_\alpha\,,
    \end{align}
\end{subequations}where we have used the identity $u^{\pm\nu}\nabla_\mu n_\nu^\pm=-n_\nu\nabla_\mu u^{\pm\nu}$ to write $K^\pm_{\tau\tau}$ in terms of the proper acceleration of an observer on the shell, $a^{\pm\mu}=u^{\pm\nu}\nabla_\nu u^{\pm\mu}$. The relevant non-zero Christoffel symbols of the BTZ metric~\eqref{eq:ext metric} are
\begin{equation}\label{eq:christoffel}
    \begin{aligned}
    \Gamma^r_{\theta\theta}&=-rf_\pm(r)\,,\quad &\Gamma^r_{t_\pm t_\pm}&=\frac12 f_\pm(r)f'_\pm(r)\,,\\ \Gamma^{r}_{rr}&=-\frac12\frac{f'_\pm(r)}{f_\pm(r)}\,,\quad &\Gamma^{t_\pm}_{t_\pm r}&=\frac12\frac{f'_\pm(r)}{f_\pm(r)}\,.
\end{aligned}
\end{equation}The relevant components of the proper acceleration are
\begin{subequations}\label{eq:proper acc}
    \begin{align}
        a^{\pm t_{\pm}}&~=~\frac{\dot{R}}{\beta_\pm f_\pm(R)}\lr{\ddot{R}+\frac{R}{\ell^2}}\,,\\
        a^{\pm r}&~=~\ddot{R}+\frac{R}{\ell^2}\,,
    \end{align}
\end{subequations}where we have introduced for convenience
\begin{equation}\label{eq: beta def}
    \beta_\pm~\coloneq~\sqrt{\dot{R}^2+f_\pm(R)}\,.
\end{equation}Combining~\eqref{eq:K components},~\eqref{eq:christoffel}, and~\eqref{eq:proper acc}, we find
\begin{equation}\label{eq:K comp}
    K^\pm_{\tau\tau}~=~-\frac{1}{\beta_\pm}\lr{\ddot{R}+\frac{R}{\ell^2}}\,,\quad K^\pm_{\theta\theta}~=~R\beta_\pm\,.
\end{equation}The resulting stress energy is
\begin{subequations}\label{eq:Shell SE}
    \begin{align}
        S_{\tau\tau}&~=~\frac{1}{8\pi R}(\beta_--\beta_+)\,,\\
        S_{\theta\theta}&~=~\frac{R^2}{8\pi \beta_-\beta_+}\lr{\ddot{R}+\frac{R}{\ell^2}}(\beta_--\beta_+)\,.
    \end{align}
\end{subequations}

We interpret the shell stress energy as a perfect fluid,
\begin{equation}
    S_{ab}~=~(\sigma+p)U_aU_b+ph_{ab}\,,
\end{equation}where $U^a=(1,0)$ is the fluid two-velocity. Explicitly, we have
\begin{equation}
    \sigma~=~-h^{\tau\tau}S_{\tau\tau}\,,\quad p~=~h^{\theta\theta}S_{\theta\theta}\,.
\end{equation} Using~\eqref{eq:Shell SE}, we find
\begin{subequations}\label{eq: sigma p}
    \begin{align}\label{eq: sigma full}
        \sigma&~=~\frac{1}{8\pi R}\lr{\beta_--\beta_+}\,,\\
        p&~=~\frac{1}{8\pi\beta_-\beta_+}\lr{\ddot{R}+\frac{R}{\ell^2}}(\beta_--\beta_+)\,.\label{eq: p full}
    \end{align}
\end{subequations}

It may be verified that the stress energy~\eqref{eq: sigma p} obeys the conservation equation
\begin{equation}\label{eq:conservation equation}
    \td{}{\tau}(\sigma R)+p\dot{R}~=~0\,.
\end{equation}By writing the circumference of the shell as $L=2\pi R$ and the total energy/rest mass of the shell as $M=\sigma L$~\cite{LoukoStability,LemosFlatShell,LemosThinShellEntropy,LemosThinShellRotating}, the conservation equation~\eqref{eq:conservation equation} may be rewritten as
\begin{equation}
    \dd M~=~-p\dd L\,.
\end{equation}

\subsection{Equilibrium}\label{sec: equilib}
We will consider in section~\ref{sec: stab analysis} the mechanical stability of the shells we have constructed by perturbing them about some equilibrium. In this section, we consider static shells located at $R=R_0$, which are defined by $\dot{R}=\ddot{R}=0$. For $M_+\geq 0$, we assume $R_0>\ell\sqrt{M_+}$; while for $M_+<0$, we assume $R_0>0$. 

At equilibrium, the density and pressure~\eqref{eq: sigma p} take the values
\begin{subequations}\label{eq: static sigma p}
    \begin{align}\label{eq:static sigma}
        \sigma_0&~=~\frac{1}{8\pi R_0}\lr{\sqrt{f_-(R_0)}-\sqrt{f_+(R_0)}}\,,\\
        p_0&~=~\frac{R_0\lr{\sqrt{f_-(R_0)}-\sqrt{f_+(R_0)}}}{8\pi\ell^2\sqrt{f_-(R_0)f_+(R_0)}}\,,\label{eq:static p}
    \end{align}
\end{subequations}in agreement with~\cite{Mann:2006yu,LemosThinShellEntropy,LemosThinShellRotating,BunneyShell} in the appropriate limits.

We will require that the shell energy density be positive, $\sigma_0>0$. To satisfy this condition, equation~\eqref{eq:static sigma} requires that the exterior mass parameter be larger than the interior, $M_+> M_-$. Inspecting~\eqref{eq:static p}, we find that positivity of $\sigma_0$ implies the positivity of $p_0$. As such, the shell stress energy satisfies the $(1+1)$-dimensional null, weak, and strong energy conditions (NEC, WEC, SEC) (cf.~\cite{BunneyShell}). The dominant energy condition (DEC), however, requires further that $\sigma_0\geq p_0$. 

We may recast the relation between $\sigma_0$ and $p_0$~\eqref{eq: static sigma p} as a linear, barotropic equation of state
\begin{equation}\label{eq:equil EOS}
    \begin{aligned}
        p_0&~=~c_s^2\sigma_0\,,\\
        c_s^2&~=~\frac{R_0^2}{\ell^2\sqrt{f_-(R_0)f_+(R_0)}}\,.
    \end{aligned}
\end{equation}Satisfying the DEC is then equivalent to the requirement that the speed of sound in the shell not exceed the speed of light, $c_s^2\leq 1$. We recall the results reported in~\cite{BunneyShell} for the three possible parameter regimes:
\begin{itemize}
    \item[I.] For $M_+>M_-\geq0$, describing two black-hole spacetimes glued together, the DEC is never satisfied.
    \item[II.] For $M_+\geq0 >M_-$, describing an interior point-particle spacetime glued to an exterior black-hole spacetime, there are two subcases:
    \begin{itemize}
        \item[(a)] For $M_++M_-\geq0$, the DEC is never satisfied.
        \item[(b)] For $M_++M_-<0$, the DEC is satisfied for shells that obey
\begin{equation}
    \frac{R_0^2}{\ell^2}\geq \frac{M_+|M_-|}{-(M_++M_-)}\,.
\end{equation}
    \end{itemize} 
    \item[III.] For $0> M_+>M_-$, describing two point-particle spacetimes glued together, the DEC is always satisfied.
\end{itemize}

\subsection{Shell dynamics}
Having considered the stress energy of a static shell in section~\ref{sec: equilib}, we consider in this section the dynamics of a shell perturbed about such an equilibrium configuration. To fully specify the problem, however, we must provide an equation of state $p(\sigma)$. As we are interested in the behaviour of the shell about an equilibrium, we need only consider the equation of state about that equilibrium and we write
\begin{equation}\label{eq: EOS}
    p~=~p_0+\lambda(\sigma-\sigma_0)\,,
\end{equation}where $\lambda$ is the squared speed of sound, which we assume to be at most the speed of light, i.e. $0<\lambda\leq 1$. We note that $\lambda$ and $c_s^2$ of section~\ref{sec: equilib} are in general different, and the two only agree in the case of a linear, barotropic equation of state. $\lambda$ is the value of the derivative $\dd p/\dd\sigma|_{\sigma=\sigma_0}$, whilst $c_s^2$ is the ratio between the equilibrium pressure and energy density, $p_0/\sigma_0$.

To find an equation of motion for the shell, we first rewrite~\eqref{eq: sigma full} as
\begin{equation}\label{eq: beta sigma}
    \beta_--\beta_+~=~8\pi R\sigma\,,
\end{equation}and we note the identity
\begin{equation}\label{eq: delta M}
    \beta_-^2-\beta_+^2~=~M_+-M_-~\eqqcolon~\Delta M\,.
\end{equation}Factorising~\eqref{eq: delta M} and using~\eqref{eq: beta sigma}, we have
\begin{equation}\label{eq: beta sum}
    \beta_+ +\beta_-~=~\frac{\Delta M}{8\pi R\sigma}\,.
\end{equation}Combining~\eqref{eq: beta sigma} and~\eqref{eq: beta sum}, we have
\begin{equation}\label{eq: beta minus}
    \beta_-~=~\frac12\lr{\frac{\Delta M}{8\pi R\sigma}+8\pi R\sigma}\,.
\end{equation}Finally, by squaring~\eqref{eq: beta minus} and using~\eqref{eq: beta def}, we find the equation of motion
\begin{subequations}\label{eq: potential}
    \begin{align}
        \dot{R}^2+V(R)&=0\,,\\
        V(R)&=\frac{R^2}{\ell^2}-\frac12(M_++M_-)-\frac{S^2}{4}-\frac{(\Delta M)^2}{4 S^2}\,,
    \end{align}
\end{subequations}where we have introduced $S=8\pi R\sigma$.

\section{Stability analysis}\label{sec: stab analysis}
In this section, we consider the mechanical stability of BTZ-BTZ thin shells against radial perturbations. Inspecting the equation of motion~\eqref{eq: potential}, the criterion for stability is~\cite{LoukoStability}
\begin{equation}\label{eq:Stab crit}
    V''(R_0)~>~0\,.
\end{equation}

The first and second derivatives of $V$~\eqref{eq: potential} are
\begin{subequations}
\begin{align}
    V'(R)&~=~\frac{2R}{\ell^2}-\frac12 S S'+\frac{(\Delta M)^2S'}{2S^3}\,,\\\nonumber
    V''(R)&~=~\frac{2}{\ell^2}-\frac12(S')^2-\frac12 SS''\\
    &+\frac{(\Delta M)^2S''}{2S^3}
    -\frac{3(\Delta M)^2(S')^2}{2S^4}\,.\label{eq:V stab}
\end{align}
\end{subequations}To evaluate $V''(R_0)$, we note the following equilibrium values,
\begin{subequations}\label{eq:S0 values}
    \begin{align}
        S_0&~=~8\pi R_0\sigma_0\,,\\
        S'_0&~=~8\pi\lrl{\td{}{R}(R\sigma)}{R=R_0}~=~-8\pi p_0\,,\\
        S''_0&~=~-8\pi\lrl{\td{p}{R}}{R=R_0}~=~\frac{8\pi\lambda(\sigma_0+p_0)}{R_0}\,,
    \end{align}
\end{subequations}where $\sigma_0$ and $p_0$ are the equilibrium energy density and pressure~\eqref{eq: static sigma p} and, in calculating $S'_0$ and $S''_0$, we have used the conservation equation~\eqref{eq:conservation equation} and the linearised equation of state~\eqref{eq: EOS} respectively. We further note that by using the equilibrium energy density and pressure values~\eqref{eq: static sigma p}, it may be shown that $V(R_0)=V'(R_0)=0$ follows as a consequence, as expected from a point of equilibrium.

To simplify $V''(R_0)$, we introduce the dimensionless variables $X=\sqrt{f_-(R_0)}$, $Y=\sqrt{f_+(R_0)}$, and~$z=R_0/\ell$. After elementary algebraic manipulations, we find
\begin{multline}\label{eq:V stab simplify}
    V''(R_0)~=~\frac{2}{R_0^2 X^2Y^2}\bigg[X^2Y^2\lr{(1+\lambda)z^2+\lambda XY}\\-z^4(X^2+XY+Y^2)\bigg]\,,
\end{multline}where we have made use of the following relations
\begin{subequations}
    \begin{align}
        S_0&~=~X-Y\,,\\
        S'_0&~=~-\frac{z^2}{R_0XY}(X-Y)\,,\\
        S''_0&~=~\frac{\lambda(X-Y)}{R_0^2XY}(XY+z^2)\,,\\
        (\Delta M)^2&~=~(X-Y)^2(X+Y)^2\,.
    \end{align}
\end{subequations}

We make a further simplification by writing $a=X/z$ and $b=Y/z$. This removes the explicit dependence on the parameter $z$ in~\eqref{eq:V stab simplify}. As such, the sign of $V''(R_0)$ depends only on the values of $a$, $b$, and a choice of $\lambda$,
\begin{multline}
    V''(R_0)~=~\frac{2z^6}{R_0^2X^2Y^2}\bigg[a^2b^2\lr{1+\lambda(1+ab)}\\-(a^2+ab+b^2)\bigg]\,.
\end{multline}We are interested only in the sign of $V''(R_0)$ and we may ignore the overall (positive) prefactor. Furthermore, we note that $a=\sqrt{1-\ell^2M_-/R_0^2}$ and $b=\sqrt{1-\ell^2M_+/R_0^2}$ are invariant under transformations of the form $(R_0,M_+,M_-)\mapsto(\kappa R_0,\kappa^2M_+,\kappa^2M_-)$. It is due to this symmetry that we are able to reduce the parameter space from three dimensions to two, simplifying the stability analysis.

Given a choice of $\lambda$, we find that the stability criterion~\eqref{eq:Stab crit} is equivalent to
\begin{equation}\label{eq:crit lambda}
    \lambda~>~\lambda_{\mrm{crit}}~\coloneq\frac{a^2+ab+b^2-a^2b^2}{a^2b^2(1+ab)}\,.
\end{equation}We may connect the critical propagation speed $\lambda_{\mrm{crit}}$ with the equilibrium energy density and pressure as follows. We consider $p_0$ and $\sigma_0$~\eqref{eq: static sigma p} as functions of $R_0$ with $\ell$ and $M_\pm$ fixed. Then, by direct calculation, one may show the following identity
\begin{equation}\label{eq:stab equilib}
    \lambda_{\mrm{crit}}~=~\td{p_0}{\sigma_0}~\eqqcolon\td{p_0}{R_0}\Big/\td{\sigma_0}{R_0}\,.
\end{equation}The stability criterion~\eqref{eq:crit lambda} is then equivalent to
\begin{equation}
    \td{p}{\sigma}~>~\td{p_0}{\sigma_0}\,.
\end{equation}That is to say that the thin shell is stable when its equation of state is stiffer than the slope of neighbouring static configurations. This interpretation of the stability criterion, as well as the relationship~\eqref{eq:stab equilib} between $\lambda_{\mrm{crit}}$ and the equilibrium energy density and pressure, hold also in the case of ($3+1$)-dimensional Minkowski-Schwarzschild thin shells~\cite{Idrissov:2026nqa}.

To ensure causal stress energy, with a speed of sound not exceeding the speed of light, we require $\lambda_{\mrm{crit}}<1$. To identify stable configurations with causal stress energy, we consider the quantity
\begin{equation}\label{eq:caus stab}
    \lambda_{\mrm{crit}}-1~=~\frac{a^2+ab+b^2-2a^2b^2-a^3b^3}{a^2b^2(1+ab)}\,.
\end{equation}If~\eqref{eq:caus stab} is negative for a given pair $(a,b)$, then the critical sound speed $\lambda_{\mrm{crit}}$ does not exceed the speed of light and by the density of the real line, there exist values of $\lambda$ satisfying $1\geq\lambda>\lambda_{\mrm{crit}}$ and that configuration is stable. In terms of the original parameters, there must then exist values of $R_0$ and $M_\pm$ corresponding to stable shells with causal stress energy. As such, we will study the sign of the numerator in~\eqref{eq:caus stab}, encoded by the function
\begin{equation}\label{eq:Q}
    Q(a,b)~\coloneq~a^2+ab+b^2-2a^2b^2-a^3b^3\,,
\end{equation}with $Q(a,b)<0$ corresponding to a stable and causal configuration and $Q(a,b)\geq0$ corresponding to unstable causal configurations.

\subsection{Large shells}\label{sec: large shell}
Before studying the three parameter regimes outlined in section~\ref{sec: equilib}, we first consider asymptotically large shells ($R_0/\ell\gg 1$). In dimensionless variables, this corresponds to the limit $z\to\infty$. We first recall that $a$ and $b$ depend on $z$ through $a=\sqrt{1-M_-/z^2}$ and $b=\sqrt{1-M_+/z^2}$. As such, we find
\begin{multline}\label{eq:Q large R}
    Q(a,b)~=~\frac{2(M_++M_-)}{z^2}\\+\frac{(M_++M_-)^2+6M_+M_-}{4z^4}+O(z^{-6})\,.
\end{multline}

As in the DEC discussion in section~\ref{sec: equilib}, the quantity $M_++M_-$ is the relevant quantity to examine. For $M_++M_-\geq0$, $Q$ is positive and we find that there are no stable and causal shells in this part of parameter space. For $M_++M_-<0$, however, $Q$ is negative and we find both stable and causal shells. In this parameter regime, causality and stability align with satisfying the DEC.

In the following sections, we will analyse the three types of shell configurations, black hole-black hole shells, black hole-point particle shells, and point particle-point particle shells by investigating the sign of the function $Q(a,b)$. We recall first that we require positive energy density $\sigma_0>0$. In section~\ref{sec: equilib}, we found that this corresponds to $M_+>M_-$. In terms of the parameters $a$ and $b$, this imposes the inequality $a>b$ for all parameter regimes. We will consider now each shell configuration in turn.

\subsection{Black hole-black hole thin shells}
We consider first the parameter space $M_+>M_-\geq0$, corresponding to two black-hole spacetimes glued together across $r=R_0$. In this parameter space, the definitions of $a$ and $b$ show $1\geq a>b>0$, where $a=1$ corresponds to $M_-=0$. To determine the sign of $Q$~\eqref{eq:Q}, we rewrite the expression as
\begin{equation}\label{eq:Q bracket}
    Q(a,b)~=~a^2(1-b^2)+ab(1-ab)+b^2(1-a^3b)\,.
\end{equation}Written in this way, it is clear from the bounds on $a$ and $b$ that each term is positive and hence $Q(a,b)>0$ for all $M_+>M_-\geq0$ and $R_0>\ell\sqrt{M_+}$. Therefore, there exist no BTZ black hole-black hole thin shells that are both stable and causal.

\subsection{Black hole-point particle thin shells}
We consider next the parameter regime $M_+\geq0>M_-$, describing an exterior black-hole spacetime glued to an interior point-particle spacetime across $r=R_0$. We first note the expression
\begin{equation}\label{eq: a2 b2}
    a^2+b^2~=~2-\frac{(M_++M_-)}{z^2}\,.
\end{equation}As in the discussion of the DEC in section~\ref{sec: equilib}, we consider two cases depending on the sign of $M_++M_-$.

We consider first the case $M_++M_-\geq0$. In this parameter space, we see from~\eqref{eq: a2 b2} that $a^2+b^2<2$. The inequality $a>b$ implies $a^2+b^2>2ab$. Combining these two inequalities, we find $1>ab$. Then, using the bound $a^2+b^2>2ab$, we find the bound
\begin{equation}\label{eq: Q bound}
    Q(a,b)~>~3ab-2a^2b^2-a^3b^3~=~ab(ab+3)(1-ab)\,.
\end{equation}In the regime $0<ab<1$, we see that the lower bound in~\eqref{eq: Q bound} is positive. As such, $Q(a,b)>0$ for all $M_++M_-\geq 0$.

\begin{figure}[!t]
    \centering
\begin{tikzpicture}
\begin{axis}[
    xmin=0, xmax=3,
    ymin=0, ymax=10,
    xlabel={$x$},
    ylabel={$y$},
    ylabel style={at={(axis description cs:0.04,0.45)},
    anchor=south,
    rotate=270
},
    samples=50,
    xtick pos=bottom,
    ytick pos=left,
    grid=both,
    grid style={thin, gray!30},
]
    \addplot[blue, very thick, domain=1:3] 
        {x^3 + 2*x^2 - x};
    \addplot[black, dashed, thick, domain=0:3] 
        {2*x};
    \addplot[black, dashed, thick] 
        coordinates {(1,0) (1,10)};
    \node at (axis cs:1.26,9) {$Q>0$};
    \node at (axis cs:2.25,7) {$Q<0$};
\end{axis}
\end{tikzpicture}
    \caption{\label{fig:MixedRegions}\justifying Black hole-point particle stability diagram with $M_++M_-<0$ and $ab>1$. Vertical black dashed line at $x=1$. Black dashed line showing $y=2x$. Blue curve $y=x^3+2x^2-x$. In the region bounded between $x=1$ and $y=x^3+2x^2-x$, labelled $Q>0$ there exist no stable and causal shell configurations. In the region bounded between $y=x^3+2x^2-x$ and $y=2x$, labelled $Q<0$, there exist choices of $\lambda>0$ satisfying $\lambda_{\mrm{crit}}<\lambda\leq1$ such that the shell is stable against mechanical radial perturbations.}
\end{figure}
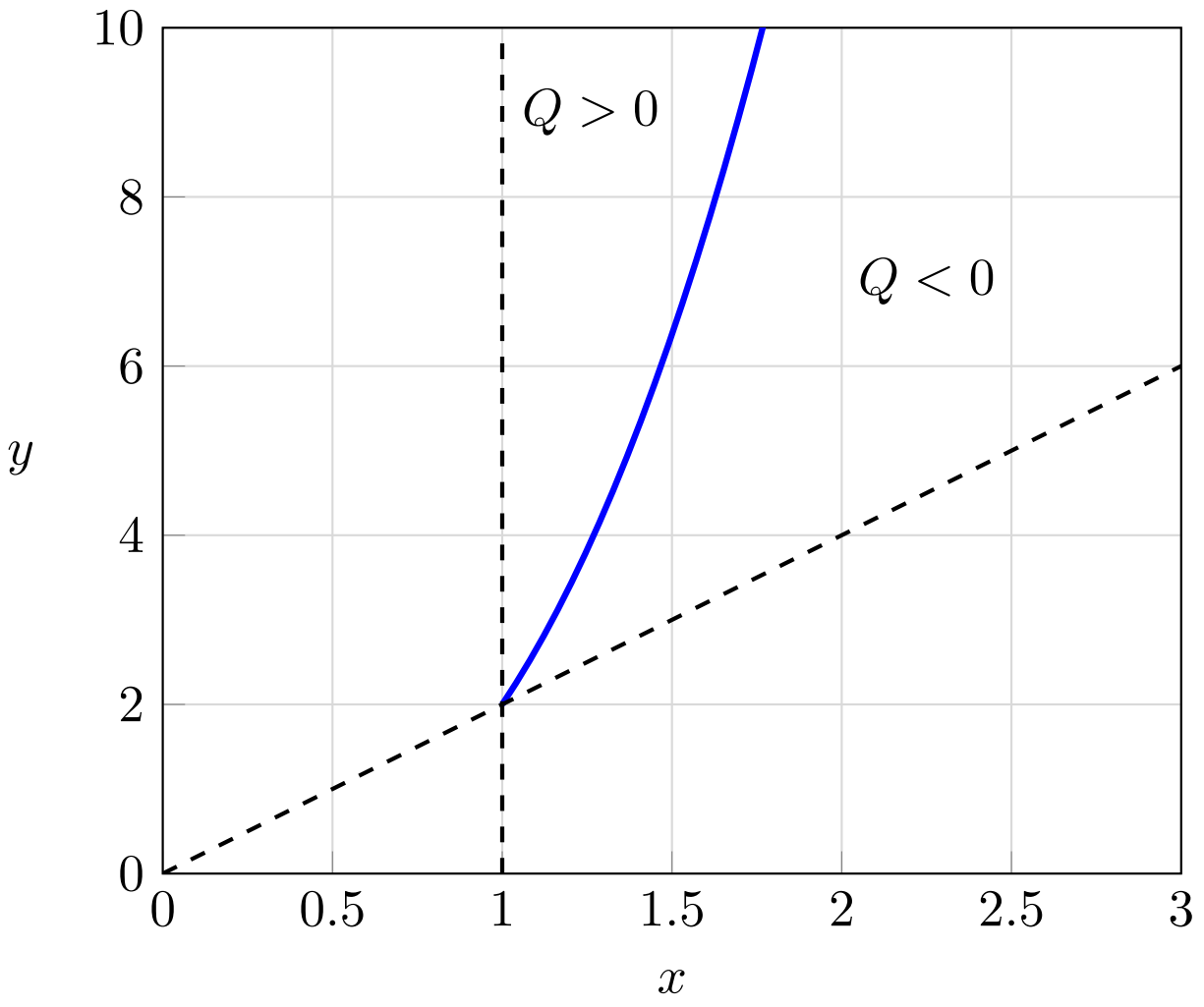
We now consider the case $M_++M_-<0$. We note
\begin{equation}\label{eq:ab c2}
    ab~=~\frac{\ell^2\sqrt{f_-(R_0)f_+(R_0)}}{R_0^2}~=~\frac{1}{c_s^2}\,,
\end{equation}where $c_s^2$ is the speed of sound~\eqref{eq:equil EOS}. Guided by the discussion of the DEC in section~\ref{sec: equilib}, we consider the parameter spaces $ab<1$ and $ab\geq 1$ separately. We note that the parameter space $M_++M_-<0$ includes $M_+=0$, corresponding to $b=1$; hence, we have $a>1\geq b>0$. 

For $ab\leq1$, we use the bound $a^2+b^2>2ab$ to arrive again at~\eqref{eq: Q bound}. As $ab\leq1$, we have $Q(a,b)>0$.

For $ab>1$, we are interested in the parameter space $a^2+b^2>2ab$ with $a>1\geq b>0$. To visualise this parameter space, it is useful to introduce coordinates $(x,y)=(ab,a^2+b^2)$, in which $Q$~\eqref{eq:Q} reads
\begin{equation}
    Q(x,y)~=~y-(x^3+2x^2-x)\,,
\end{equation}where $y>2x$ and $x>1$. Note that the transformation from $(a,b)$ to $(x,y)$ is invertible. 

In this parameter space, $Q$ may take either sign; for $y>x^3+2x^2-x$, we have $Q>0$, whilst for $y<x^3+2x^2-x$, we have $Q<0$. The relevant regions are shown in figure~\ref{fig:MixedRegions}. Unlike the other shell configurations, there exist regions where stable and causal shell configurations are possible and regions where they are not permitted. We see from section~\ref{sec: large shell} that shells of large radii will be stable as $M_++M_-<0$ (cf.~\eqref{eq:Q large R}).

To summarise, if $M_++M_-\geq0$, there are no stable and causal configurations. If $M_++M_-<0$ with $ab\leq1$, corresponding via \eqref{eq:ab c2} to $c_s^2\geq 1$, there are also no stable and causal configurations. Finally, for $M_++M_-<0$ with $ab>1$ ($c_s^2<1$), there are regions in parameter space corresponding to stable shells comprised of causal stress energy, and also regions without stable and causal shells. Compared with the discussion in section~\ref{sec: equilib}, we find that this behaviour aligns well with satisfying the DEC. However, we find that the conditions of stability and causality are stronger than the DEC. In particular, we see within this parameter regime that satisfying the DEC is a necessary but not sufficient condition for stable and causal shells.

\subsection{Point particle-point particle thin shells}
Finally, we consider the parameter regime $0>M_+>M_-$, describing two point-particle spacetimes glued together across $r=R_0$. In this parameter space, we have $a>b>1$. Expressing $Q$~\eqref{eq:Q} as
\begin{equation}
    Q(a,b)~=~a^2(1-b^2)+ab(1-ab)+b^2(1-a^3b)\,,
\end{equation}it is then clear that each of the brackets $(1-b^2)$, $(1-ab)$, and $(1-a^3b)$ is negative within this range of parameters. As such, $Q(a,b)<0$ for all $0>M_+>M_-$ and $R_0>0$. Hence, for all BTZ point particle-point particle thin shells, there exist $\lambda\leq1$ such that the shell is mechanically stable against radial perturbations.

\section{Conclusions}\label{sec:conc}
In this paper, we have investigated the linear stability of thin shells surrounding ($2+1$)-dimensional black holes and point-particle spacetimes that are locally anti de Sitter. The simplicity of the corresponding metric functions allows for a mathematically tractable stability analysis. By imposing the requirement of causal propagation on the shell, we have reduced the stability problem to determining the sign of a polynomial in two variables associated with the mass parameters of the interior and exterior spacetimes. This formulation provides a concise characterisation of the conditions under which the thin shell is linearly stable against radial mechanical perturbations.

We found that when the interior and exterior spacetimes describe black holes, there exist no stable configurations with positive stress energy that are causal. By contrast, we found that when the interior and exterior spacetimes describe point particles, all stress with causal and positive stress energy are stable. Between these two are solutions with a point-particle interior metric and black-hole exterior metric. If the sum of the two mass parameters is non-negative, there exist no stable and causal configurations. If the sum of the two mass parameters is strictly negative, then there exist both stable and unstable causal configurations.

The stability of thin shells around non-rotating black holes in $3+1$ dimensions with $\Lambda=0$ was studied in~\cite{LoukoStability}. It was found that there exist stable Schwarzschild black-hole configurations with positive shell stress energy, contrasting the case of ($2+1$)-dimensional black holes with $\Lambda<0$. The results of both investigations may be unified, however, in their conclusions that the dominant energy condition is a necessary condition for the stability of thin shells.

\section{Acknowledgements}\label{sec:: acknowledgements}
We thank Anuar Idrissov for making us aware of~\cite{Idrissov:2026nqa} and of the relationship between the shell stability criterion and the equilibrium energy density and pressure (cf.~\eqref{eq:stab equilib}). The work of CRDB was supported by United Kingdom Research and Innovation Engineering and Physical Sciences Research Council (EPSRC) (EP/W524402/1). This work was supported in part by the Natural Sciences and Engineering Research Council of Canada.

\bibliography{zz_bibliography}

\end{document}

%% file: zz_preamble.tex
\usepackage{dcolumn}
\usepackage{amsmath}  
\usepackage{amsfonts} 
\usepackage{textcomp}
\usepackage[utf8]{inputenc} 
\usepackage[T1]{fontenc}    
\usepackage{hyperref}       
\usepackage{url}            
\usepackage{booktabs}       
\usepackage{nicefrac}       
\usepackage{microtype}      
\usepackage{lipsum}
\usepackage[pdftex]{graphicx}
\usepackage{caption}
\usepackage{amssymb, mathtools, amsthm}
\usepackage{pgfplots}
\usepgfplotslibrary{fillbetween}
\usepackage{mathrsfs}
\usepackage{tensor}
\usepackage[dvipsnames]{xcolor}
\usepackage{todonotes}
\usepackage{float} 
\usepackage{ragged2e}
\usepackage{scalerel}
\usepackage[normalem]{ulem}
\usepackage[english]{babel}
\usepackage{graphicx}
\usepackage{dcolumn}
\usepackage{bm}
\usepackage{blindtext}
\usepackage{verbatim}
\usepackage{relsize}
\usepackage{musicography}
\usepackage{blindtext}
\usepackage{cancel}
\usepackage{physics}
\usepackage{epstopdf}
\usepackage{mathtools}
\usepackage{blindtext}
\usepackage{color}
\usepackage{epsfig}
\usepackage{pst-grad} 
\usepackage{pst-plot} 
\usepackage{hyperref}
\usepackage{verbatim}
\usepackage{slashed}
\usepackage{subcaption}
\usepackage{dsfont}
\usepackage[english]{babel}
\usepackage{cleveref}


%

\newcommand{\ee}{\mathrm{e}}
\newcommand{\xx}{\mathsf{x}}

\usepackage{float}
\usepackage{tikz-cd}
\usepackage{amsthm}
\usepackage{geometry}
 \geometry{
 a4paper,
 total={170mm,257mm},
 left=20mm,
 top=20mm,
 }
\usepackage{braket}


\hypersetup{  colorlinks,
              linktoc         = page, 
              urlcolor        = {green!50!blue},
              linkcolor       = {Bittersweet!80!black}, 
              urlcolor        = {Bittersweet!80!black}, 
              citecolor       = {cyan!50!black}, 
              anchorcolor     = {yellow}
}

\numberwithin{equation}{section}


\theoremstyle{plain}

\theoremstyle{definition}



\newcommand{\mrm}[1]{\mathrm{#1}}

\newcommand{\ms}[1]{\mathscr{#1}}

\newcommand{\lr}[1]{\left(#1\right)}

\newcommand{\lrb}[1]{\left[#1\right]}

\newcommand{\lrl}[2]{\!\left.#1\right|_{#2}}

\usepackage[final]{showlabels}


\newcommand{\td}[2]{\ensuremath{\frac{\dd #1}{\dd #2}}}

\newcommand{\beq}{\begin{equation}}
\newcommand{\eeq}{\end{equation}}

\newcommand{\ba}{\begin{align}}
\newcommand{\ea}{\end{align}}

\allowdisplaybreaks[1] 